\documentclass[reprint,nofootinbib,amsmath,amssymb,aps,prd]{revtex4-2}
\usepackage[T1]{fontenc}
\usepackage{lmodern}
\usepackage{array}
\usepackage{graphicx}
\usepackage[dvipsnames]{xcolor}
\usepackage[colorlinks=true,linkcolor=Magenta,citecolor=Blue,urlcolor=NavyBlue]{hyperref}

\begin{document}

\title{A Gauss recursion for post-Newtonian scattering of spinning compact binaries}
\author{Yan Cao}

\affiliation{\begin{footnotesize}
School of Physics, Nanjing University, Nanjing 210093, China
\end{footnotesize}}

\begin{abstract}
We present a recursive method for solving the Gauss equations for hyperbolic orbits subject to local-in-time perturbations and apply it to the post-Newtonian (PN) scattering of two spinning compact objects. For arbitrary mass ratios and incoming spin orientations, we compute the direction of the outgoing momentum through 4PN order and the outgoing spins through 3.5PN order. The calculation includes radiation reaction and the 4PN tail, with no truncation in the post-Minkowskian expansion. These results enable us to compute the gravitational-wave displacement memory generated by the scattering through 4PN order. For nonprecessing spins, we independently derive a conservative quasi-Keplerian parametrization of elliptic, hyperbolic, and parabolic orbits through 3.5PN order. We relate the elliptic and hyperbolic solutions by analytic continuation and verify that the scattering angle obtained from the hyperbolic solution agrees with the conservative result of the Gauss recursion.
\end{abstract}

\maketitle

\onecolumngrid
\section{Introduction}

The gravitational scattering of two compact objects is a fundamental aspect of the two-body problem in general relativity (GR). Recent advances in the post-Minkowskian (PM) approach to this problem have drawn on techniques developed for computing scattering amplitudes~\cite{jakobsen2023conservativescatteringspinningblack,jakobsen2023dissipativescatteringspinningblack,Driesse_2025,Driesse_2026,clark2026binaryblackholescattering,bini2026radiatedenergyspectrumradiated}. For spinning binaries, the changes in the momenta and spins of both bodies have been computed to high PM orders~\cite{jakobsen2023conservativescatteringspinningblack,jakobsen2023dissipativescatteringspinningblack}. A complementary approach is to compute scattering observables in the post-Newtonian (PN) approximation without truncating the PM expansion.\footnote{While the PM expansion retains the full dependence on the incoming speed at each order in Newton's constant, the PN expansion is suited to slow encounters in the weak-field regime even when the scattering angle is large. Note that even the Newtonian scattering angle requires infinitely many PM orders to reproduce in full.} Within the effective-one-body formalism, Bini and Damour~\cite{Bini_2017} computed the conservative scattering angle through 4PN order for nonspinning binaries and the spin--orbit contribution through 3.5PN order. More recently, Trestini and Steinhoff~\cite{trestini2026constantsmotionfundamentalfrequencies} obtained the spin-dependent contributions to the conservative scattering angle through 4PN order for nonprecessing spins. For generic spin orientations, however, the motion is generally nonplanar, and a single scattering angle no longer suffices to specify the direction of the outgoing momentum~\cite{clark2026binaryblackholescattering}. The spins generally precess during the encounter. Effective-one-body models have also been used to study the scattering of black holes with generic spin orientations~\cite{albanesi2025effectiveonebodymodelinggenericcompact,gamboa2026enablinggravitationalwaveastronomyspinprecessing}.

Given the equations of motion of two spinning compact objects to a certain PN order, how can one systematically compute the changes in their momenta and spins during the encounter? Besides the approaches adopted in previous high-order PN calculations, the Gauss equations, familiar from the classical theory of planetary perturbations, provide another starting point. In his manuscript on the perturbations of Pallas (written around 1815), Gauss derived the planetary equations and noted that the calculation could be repeated using the orbital elements obtained at first order~\cite{Gauss_2011}. To study the high-order PN corrections to bound orbits, Mora and Will~\cite{Mora_2004} employed a two-time-scale analysis to solve the Gauss equations recursively. The Gauss and Lagrange planetary equations have also been used to study the effects on hyperbolic encounters of astrophysical environments as well as PN corrections in GR and modified theories of gravity~\cite{Chowdhuri_2024,Iorio_2024,cheng2025effectsblackholeenvironments,brax2025scalarkicksmemory,Singh_2026}. For example, Ref.~\cite{cheng2025effectsblackholeenvironments} obtained analytic expressions for the changes in the orbital elements due to several low-order PN corrections by integrating the Gauss equations along a Newtonian hyperbola. In particular, the scattering angle through 1PN order can be written as $\chi=2F-\pi+\Delta\varphi_0$, with the periastron shift\footnote{This cannot be obtained directly from an analytic continuation of the well-known 1PN periastron shift: $\Delta \varphi_0=6\pi M/[a(1-e^2)]$ for a bound orbit.}
\begin{equation}
	\Delta\varphi_0=\frac{M}{a(e^2-1)}
	\left[6F+\sqrt{e^2-1}\left(2+5\nu+\frac{4-5\nu}{e^2}\right)\right],
\end{equation}
where $M$ is the total mass of the binary, $a>0$ and $e>1$ are the semimajor axis and eccentricity of the incoming osculating orbit (in the notation of Sec.~\ref{sec:spinning-scattering}, $a=M/|\mathbf{v}^-|^2$ and $e=|\mathbf{e}^-|$), $F=\arccos(-1/e)$, and $\nu$ is the symmetric mass ratio. Extending the calculation to higher PN orders requires going beyond first-order perturbation theory. Already at 2PN order, for example, one must account for the second iteration of the 1PN acceleration in addition to the direct contribution of the 2PN acceleration.

In this paper, we present a recursive solution of the Gauss equations for scattering orbits. For bound orbits, one is often interested in the secular evolution of the orbital elements over many periods, whereas for scattering in GR we use their total changes from past to future timelike infinity to compute gauge-invariant observables. We describe the osculating orbit by its specific angular momentum and eccentricity vectors and evolve both vectors together with the spins of the two bodies. The incoming longitude can be held fixed throughout the perturbative expansion, whereas the outgoing longitude must itself be determined order by order. We apply this method to the scattering of two compact objects with arbitrary masses and incoming spin orientations. Consequently, we obtain the direction of the outgoing momentum through 4PN order and the outgoing spins through 3.5PN order. One application of these results is the calculation of the gravitational-wave displacement memory. The ordinary contribution is fixed by the incoming and outgoing four-momenta of the two bodies~\cite{Braginsky:1987kwo}, whereas the null contribution depends on the angular distribution of the radiated energy~\cite{PhysRevD.45.520,Bieri_2014}. Based on our results, both contributions can be computed through 4PN order.

For nonprecessing spins, we also pursue an independent approach based on the quasi-Keplerian parametrization introduced by Damour and Deruelle~\cite{AIHPA_1985__43_1_107_0}. We derive the conservative parametrization of elliptic, hyperbolic, and parabolic orbits through 3.5PN order and establish the relation between the elliptic and hyperbolic solutions under analytic continuation. The scattering angle obtained from the hyperbolic solution provides an independent check of the result based on Gauss recursion.

This paper is organized as follows. In Sec.~\ref{sec:gauss}, we present the Gauss equations and their recursive solution for scattering orbits. This recursion is applied in Sec.~\ref{sec:spinning-scattering} to the scattering of two spinning compact objects. Section~\ref{sec:memory} is devoted to the calculation of the displacement memory. We conclude in Sec.~\ref{sec:conclusion}. The conservative quasi-Keplerian parametrization is derived in Appendix~\ref{app:qk}. Throughout this paper, we use units in which $c=G=M=1$ unless stated otherwise, where $M$ is the total mass of the binary.

\section{Gauss equations and their recursive use}
\label{sec:gauss}

Consider two bodies interacting solely through gravity and denote their positions by $\mathbf{r}_1(t)$ and $\mathbf{r}_2(t)$. Let $\mathbf{r}(t)=\mathbf{r}_1(t)-\mathbf{r}_2(t)$ be the relative position and $\mathbf{v}=\dot{\mathbf{r}}$ the relative velocity, where an overdot denotes differentiation with respect to time $t$. The Newtonian orbit (with $\dot{\mathbf{v}}=-\mathbf{e}_r/r^2$) has constant specific angular momentum $\mathbf{h}=\mathbf{r}\times\mathbf{v}$ and eccentricity vector $\mathbf{e}=\mathbf{v}\times\mathbf{h}-\mathbf{e}_r$, where $r=|\mathbf{r}|$ and $\mathbf{e}_r=\mathbf{r}/r$. Under the perturbing acceleration $\mathbf{a}=\dot{\mathbf{v}}+\mathbf{e}_r/r^2$ and the torque $\mathbf{T}_I$ on body $I\in\{1,2\}$ with spin $\mathbf{S}_I$, the Gauss equations for the osculating orbit,\footnote{The osculating orbit is a Keplerian orbit that shares the instantaneous position $\mathbf{r}$ and velocity $\mathbf{v}$ of the exact orbit. Here we choose the mass parameter of such an orbit to be $M$.} together with the spin evolution, read
\begin{equation}
\dot{\mathbf{h}}=\mathbf{r}\times\mathbf{a},\qquad \dot{\mathbf{e}}=\mathbf{a}\times\mathbf{h}+\mathbf{v}\times\dot{\mathbf{h}},\qquad \dot{\mathbf{S}}_I=\mathbf{T}_I .
\label{eq:gauss-vector}
\end{equation}
We also use a fixed Cartesian basis $\{\mathbf{e}_x,\mathbf{e}_y,\mathbf{e}_z\}$, and write $h_i=\mathbf{h}\cdot\mathbf{e}_i$ for $i\in\{x,y,z\}$. For convenience, we use the projected longitude $f$ of $\mathbf{r}$ in the $z=0$ plane to evolve the orbit. For $h_z>0$, it follows from $\mathbf{h}\cdot\mathbf{e}_r=0$ that $\mathbf{e}_r=(h_z\cos f,h_z\sin f,-w)/\sqrt{h_z^2+w^2}$, where $w=h_x\cos f+h_y\sin f$. With $h=|\mathbf{h}|$, we have
\begin{equation}
u=\frac{1}{r}=\frac{1+\mathbf{e}\cdot\mathbf{e}_r}{h^2},\qquad \mathbf{v}=\frac{\mathbf{h}\times(\mathbf{e}+\mathbf{e}_r)}{h^2},\qquad \frac{dt}{df}=\frac{1-(\mathbf{e}_r\cdot\mathbf{e}_z)^2}{h_z u^2}.
\label{eq:gauss-reconstruction}
\end{equation}

Consider the case of a scattering orbit. At zeroth order, the orbit is a Keplerian hyperbola fixed by the relative velocity and the impact parameter at past timelike infinity, with $\mathbf{h}_0=h_0\mathbf{e}_z$, $\mathbf{e}_0=e_0\mathbf{e}_x$, and incoming longitude $-F$, where $e_0>1$ and $F=\arccos(-1/e_0)$. We hold the direction of the incoming velocity fixed in the perturbative expansion; at past (timelike) infinity, $\mathbf{e}_r$ is antiparallel to that velocity, so the incoming longitude remains $-F$ at every order. Let $\lambda$ be a formal perturbation parameter. For $\mathbf{Y}=(\mathbf{h},\mathbf{e},\mathbf{S}_1,\mathbf{S}_2)$, we consider equations of motion of the form $d\mathbf{Y}/df=\mathbf{F}(\mathbf{Y},f;\lambda)=\mathcal{O}(\lambda)$. Perturbatively, this can be solved by the recursion
\begin{equation}
	\mathbf{Y}_{n\ge 1}(f)=[\lambda^n]\mathbf{Y}=\mathbf{Y}_n^-+\int_{-F}^{f}[\lambda^n]\mathbf{F}(\mathbf{Y}_{<n}(s),s;\lambda)\,ds,
	\label{eq:gauss-recursion}
\end{equation}
where $\mathbf{Y}_n^-=\mathbf{Y}_n(-F)$, $\mathbf{Y}_{<n}=\mathbf{Y}_0+\sum_{j=1}^{n-1}\lambda^j\mathbf{Y}_j$ and $\mathbf{Y}_0=(\mathbf{h}_0,\mathbf{e}_0,\mathbf{S}_1^-,\mathbf{S}_2^-)$, where $\mathbf{S}_{1,2}^-$ are the incoming spins. The notation $[\lambda^n]$ extracts the coefficient of $\lambda^n$ in a series in $\lambda$, e.g., $[\lambda^3](1+2\lambda^3)=2$. The Gauss equations can also be written in a scalar form, but this form is cumbersome to use in the scattering problem involving precessing spins beyond first order in perturbation theory~\cite{cheng2025effectsblackholeenvironments}.

We also solve for the outgoing longitude $f^+$, defined by $u(f^+)=0$, with a perturbative expansion:   $f^+=F+\sum_{n\geq1}\lambda^n d_n$. At zeroth order, $1/r=u_0(f)=(1+e_0\cos f)/h_0^2$, and $(du_0/df)_{f=F}=-D/h_0^2$, where $D=\sqrt{e_0^2-1}$. Hence we can write
\begin{equation}
d_n=\frac{h_0^2[\lambda^n]u(f_{<n}^+)}{D},\qquad f_{<n}^+=F+\sum_{j=1}^{n-1}\lambda^j d_j .
\label{eq:gauss-endpoint}
\end{equation}
Evaluating $\mathbf{v}$ and $\mathbf{S}_I$ at $f^+$ then gives their outgoing values.

\begin{figure}[h!]
	\centering
	\includegraphics[width=0.8\columnwidth]{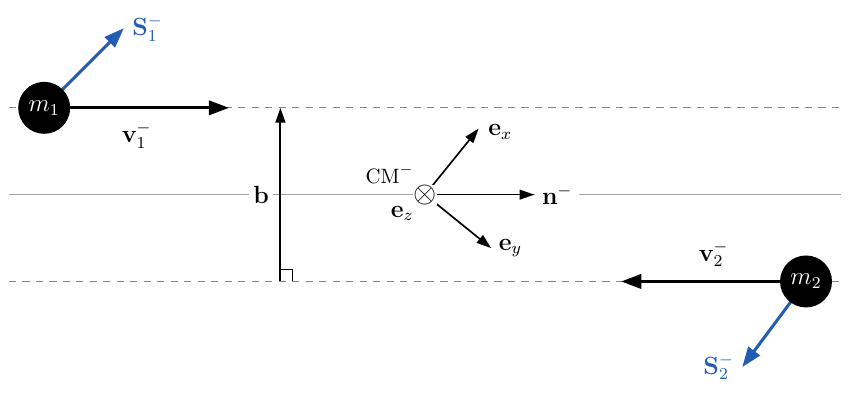}
	\caption{Schematic of the two bodies in $\mathrm{CM}^-$. The impact parameter $\mathbf b$ points from the asymptote of body~2 to that of body~1. The unit vector $\mathbf e_z=\mathbf b\times\mathbf n^-/|\mathbf b|$ points into the page.}
	\label{fig:incoming}
\end{figure}

\section{Scattering of spinning compact binaries}
\label{sec:spinning-scattering}

In this section, we apply the procedure sketched above to a realistic example, namely the scattering of two spinning compact objects in GR. For the PN expansion, we use $\lambda$ to count powers of $1/c$, where $c$ is the speed of light. The perturbations in Eq.~\eqref{eq:gauss-recursion} then start at order $\lambda^2$. Let $m_I$ be the two masses, $M=m_1+m_2$, and $\mu=m_1m_2/M$. We denote the incoming and outgoing center-of-mass (CM) frames by $\mathrm{CM}^-$ and $\mathrm{CM}^+$, respectively. We specify the encounter in $\mathrm{CM}^-$ by the reduced energy $E_n=(\mathcal E^- -M)/\mu$, the canonical orbital angular momentum per unit reduced mass $L=|\mathbf r\times\mathbf p|^-/\mu$, and the incoming spins $\mathbf S_I^-$ in the respective rest frames. At past and future timelike infinity, the rest frame of body $I$ is obtained by a boost along its momentum from $\mathrm{CM}^-$. The total energy at past infinity is $\mathcal E^-$, and $\mathbf p$ is the canonical momentum conjugate to $\mathbf r=\mathbf r_1-\mathbf r_2$, where $\mathbf r_I$ is the canonical position of body $I$. At 0PN, the hyperbolic orbit has $h_0=L$ and eccentricity $e_0=\sqrt{1+2E_nL^2}$. We use $\mathbf e_z$ for the direction of incoming canonical orbital angular momentum, so that $(\mathbf r\times\mathbf p)^-=\mu L\mathbf e_z$, and $\mathbf n^-=(\mathbf e_x+D\mathbf e_y)/e_0$ for the direction of incoming momentum of body~1 at past infinity.

For two free particles with total energy $\mathcal E$ in $\mathrm{CM}^-$, the magnitude of either particle's three-momentum is $q(\mathcal E)=(2\mathcal E)^{-1}\sqrt{(\mathcal E^2-M^2)[\mathcal E^2-(m_1-m_2)^2]}$. At past infinity,
\begin{equation}
\mathbf v^-=q^-(1/E_1^-+1/E_2^-)\mathbf n^-,\qquad \mathbf h^-=\mu L(1/E_1^-+1/E_2^-)\mathbf e_z,\qquad \mathbf e^-=\mathbf v^-\times\mathbf h^-+\mathbf n^-,
\label{eq:spinning-initial-data}
\end{equation}
where $q^-=q(\mathcal E^-)$ and $E_I^-=\sqrt{m_I^2+(q^-)^2}$.

With the incoming spins specified, the encounter can also be described by the relative velocity $\mathbf v^-$ and the impact parameter $\mathbf b=\lim_{t\to-\infty}[\mathbf r-(\mathbf r\cdot\mathbf n^-)\mathbf n^-]$ in $\mathrm{CM}^-$. The magnitude of $\mathbf v^-$ determines $q^-$ through Eq.~\eqref{eq:spinning-initial-data}, giving $E_n=(E_1^-+E_2^--M)/\mu$ and $L=q^-|\mathbf b|/\mu$ when $\mathbf b$ is defined using the same canonical worldlines as $L$. For a fixed choice of worldlines, the same kinematics can be described by the incoming four-velocities $u_I^\mu$ and an impact parameter $b^\mu$ satisfying $b_\mu u_I^\mu=0$ for both bodies. The condition $m_1u_1^i+m_2u_2^i=0$ then gives $b^\mu=(0,\mathbf b)$ in $\mathrm{CM}^-$.

We write the perturbing acceleration through 4PN and the torque through 3.5PN, including spin--orbit (SO) coupling and radiation reaction (RR), as
\begin{equation}
\begin{aligned}
\mathbf{a}(t)&=\mathbf{a}_{\rm 1PN}+\mathbf{a}_{\rm 2PN}+\mathbf{a}_{\rm 2.5PN}+\mathbf{a}_{\rm 3PN}+\mathbf{a}_{\rm 3.5PN}+\mathbf{a}_{\rm 4PN} +\mathbf{a}_{\rm 4PN}^\text{tail}
\\
&\quad+\mathbf{a}_{\rm 1.5PN}^\text{spin}+\mathbf{a}_{\rm 2PN}^\text{spin}+\mathbf{a}_{\rm 2.5PN}^\text{spin}+\mathbf{a}_{\rm 3PN}^\text{spin}+\mathbf{a}_{\rm 3.5PN}^\text{spin}+\mathbf{a}_{\rm 4PN}^\text{spin}
+\mathbf{a}_{\rm 4PN}^\text{spin,RR},
\\
\mathbf{T}_I &
=\mathbf T_I^{\rm SO}+\mathbf T_I^{S^2}+\mathbf T_I^{S^3}+\mathbf T_I^{S^4}+\mathbf T_I^{\mathrm{RR}}
\\
&
=
\mathbf T_I^{\mathrm{1PN}}
+\mathbf T_I^{\mathrm{1.5PN}}
+\mathbf T_I^{\mathrm{2PN}}
+\mathbf T_I^{\mathrm{2.5PN}}
+\mathbf T_I^{\mathrm{3PN}}
+\mathbf T_I^{\mathrm{3.5PN}}+\mathbf T_I^{\mathrm{3.5PN,RR}}.
\end{aligned}
\label{eq:spinning-pn-input}
\end{equation}
We take $\mathbf{a}_{\rm 1PN}$, $\mathbf{a}_{\rm 2PN}$, $\mathbf{a}_{\rm 3PN}$, and $\mathbf{a}_{\rm 4PN}$ from Ref.~\cite{blanchet2026innermoststablecircularorbit}. For $\mathbf{a}_{\rm 1.5PN}^\text{spin}$, $\mathbf{a}_{\rm 2PN}^\text{spin}$, $\mathbf{a}_{\rm 2.5PN}^\text{spin}$, $\mathbf{a}_{\rm 3PN}^\text{spin}$, $\mathbf{a}_{\rm 3.5PN}^\text{spin}$, $\mathbf{a}_{\rm 4PN}^\text{spin}$, and the conservative part of $\mathbf{T}_I$, we use the canonical Hamiltonian $H(\mathbf{r},\mathbf{p},\mathbf{S}_{1,2})$ of Refs.~\cite{Levi_2016,Levi_2015,Levi_2021}, with Poisson brackets $\{S_{Ii},S_{Jj}\}=\delta_{IJ}\sum_{k=x,y,z}\epsilon_{ijk}S_{Ik}$ and $\{S_{Ii},r_j\}=\{S_{Ii},p_j\}=0$, which gives
\begin{align}
\dot{\mathbf p} &=-\partial_{\mathbf r}H,\qquad \mathbf v=\partial_{\mathbf p}H,\qquad \mathbf T_I=(\partial_{\mathbf S_I}H)\times\mathbf S_I,
\\
\dot v_i&=\sum_{j=x,y,z}\left(\frac{\partial^2 H}{\partial r_j\,\partial p_i}v_j+\frac{\partial^2 H}{\partial p_j\,\partial p_i}\dot p_j+\sum_{I=1}^2\frac{\partial^2 H}{\partial S_{I,j}\,\partial p_i}T_{I,j}\right),
\label{eq:spinning-hamiltonian-input}
\end{align}
where $\mathbf T_I$ denotes only the conservative torque in the equations derived from $H$. For given $\mathbf r$, $\mathbf v$, and $\mathbf S_{1,2}$, we solve $\mathbf v=\partial_{\mathbf p}H$ perturbatively for $\mathbf p$ and use $\mathbf p(\mathbf r,\mathbf v,\mathbf S_{1,2})$ to evaluate $\dot{\mathbf{v}}$ and $\mathbf T_I$. We use the coordinate transformation~\cite{Arun_2009}:
\begin{equation}
\mathbf r_{\text{BT}}=\mathbf r_{\text{harmonic}}+\frac{8\mu}{3Mr}(\mathbf v-\dot r\,\mathbf e_r)
\end{equation}
to transform the equations of motion of Ref.~\cite{Nissanke_2005} from harmonic to Burke--Thorne (BT) coordinates at 2.5PN, where $r$, $\dot r$, $\mathbf e_r$, and $\mathbf v$ are given in harmonic coordinates. At 3.5PN, we include the effect of this transformation on the 1PN equations of motion without adding a 3.5PN term to the transformation itself. We take $\mathbf{a}_{\rm 4PN}^\text{spin,RR}$ and $\mathbf T_I^{\mathrm{3.5PN,RR}}$ from Ref.~\cite{Maia_2017} with the Newton--Wigner (NW) spin supplementary condition. Since $\mathbf S_I\cdot\mathbf T_I=0$ even with radiation reaction, $|\mathbf S_I|$ remains constant through 3.5PN.

We apply Eqs.~\eqref{eq:gauss-recursion} and \eqref{eq:gauss-endpoint} to the local-in-time perturbations in Eq.~\eqref{eq:spinning-pn-input} and evaluate the nonlocal 4PN tail separately on the Newtonian hyperbola. At fixed $e_0$, we obtain
\begin{equation}
\mathbf n^+=\frac{-\mathbf e_x+D\mathbf e_y}{e_0}+\sum_{k=2}^{8}\frac{\mathbf n_k^+}{L^k},\qquad \mathbf S_I^+=\mathbf S_I^-+\sum_{k=2}^{7}\frac{\mathbf S_{I,k}^+}{L^k},
\label{eq:spinning-outgoing-series}
\end{equation}
where $\mathbf n^+$ is the direction of body~1's outgoing three-momentum in $\mathrm{CM}^+$ through 4PN and $\mathbf S_I^+$ are the spins in the respective rest frames through 3.5PN. The boost to $\mathrm{CM}^+$ changes the direction of the relative velocity only beyond 4PN, so $\mathbf e_r(f^+)$ gives $\mathbf n^+$ through 4PN. Radiation reaction contributes to both $\mathbf n^+$ and $\mathbf S_I^+$, whereas the 4PN tail contributes only to $\mathbf n^+$.

With radiation reaction and the tail omitted, the direction of the outgoing momentum and the outgoing spins are
\begin{equation}
(\mathbf N_{\rm c},\mathbf S_{I,\rm c})= \left.\left(1+\mathcal X+\frac{\mathcal X^2}{2}+\frac{\mathcal X^3}{6}+\frac{\mathcal X^4}{24}\right) (\mathbf N,\mathbf S_I)\right|_{(\mathbf{N},\mathbf{L},\mathbf{S}_I)=(\mathbf n_0,L\mathbf e_z,\mathbf S_I^-)},
\label{eq:spinning-conservative-outgoing}
\end{equation}
where the right-hand side is expanded to the orders in Eq.~\eqref{eq:spinning-outgoing-series}, $\mathbf N$ is the unit vector along the relative momentum and $\mathbf L$ the canonical orbital angular momentum per unit reduced mass, with $L=|\mathbf L|$ and $\mathbf N\cdot\mathbf L=0$. The initial value of $\mathbf N$ is the direction of the outgoing momentum at Newtonian order, $\mathbf n_0=(-\mathbf e_x+D\mathbf e_y)/e_0$. The first-order differential operator $\mathcal X$ is defined by
\begin{equation}
\mathcal X\mathbf N=\sum_{p=1}^7\frac{A_p\mathbf t-(\boldsymbol\ell_p\cdot\mathbf N)\mathbf L/L}{L^{p+1}},\qquad \mathcal X\mathbf L=\sum_{p=1}^7\frac{\boldsymbol\ell_p}{L^p},\qquad \mathcal X\mathbf S_I=\sum_{p=1}^7\frac{\mathbf U_{I,p}}{L^p},
\label{eq:spinning-operator}
\end{equation}
where $\mathbf t=(\mathbf L\times\mathbf N)/L$. The coefficients $A_p$, $\mathbf U_{I,p}$, and $\boldsymbol\ell_p$ are
\begin{equation}
A_p=A_p^0+(D\partial_D-p)G_p,\qquad \mathbf U_{I,p}=(\nu\partial_{\mathbf S_I}G_p)\times\mathbf S_I,\qquad \boldsymbol\ell_p=-\sum_I\mathbf U_{I,p}/\nu,
\end{equation}
where $\nu=\mu/M$, $A_p^0$ and $G_p$ are given in Table~\ref{tab:outgoing-coefficients}, and $\partial_D G_p$ is evaluated at fixed $\mathbf N$, $\mathbf L/L$, and $\mathbf S_I$. In successive applications of $\mathcal X$, we hold $E_n$ fixed and treat $D=\sqrt{2E_n}|\mathbf L|$ as a function of $\mathbf L$.

We define a symmetric tensor
\begin{equation}
\mathbf Q=\frac{\mathbf S_1\otimes\mathbf S_2+\mathbf S_2\otimes\mathbf S_1+\sum_I \kappa_I(X_J/X_I)\mathbf S_I\otimes\mathbf S_I}{2\nu},
\label{eq:spinning-quadrupole}
\end{equation}
where $X_I=m_I/M$, $J\ne I$, and the coefficient $\kappa_I$ gives the spin-induced mass quadrupole of body $I$, $-\kappa_I(S_{Ii}S_{Ij}-\delta_{ij}|\mathbf S_I|^2/3)/m_I$, with $\kappa_I=1$ for a black hole.
\begin{table}[hbp]
\caption{The coefficients $A_p^0$ and $G_p$.}
\label{tab:outgoing-coefficients}
\begin{ruledtabular}
\begin{tabular}{cll}
$p$ & $A_p^0$ & $G_p$\\
\hline
$1$ & $P_2$ & $0$\\
$2$ & $0$ & $\sum_I S_{IZ}\psi_{I,2}/\nu$\\
$3$ & $P_4$ & $(F+D)(Q_{XX}+Q_{YY}-2Q_{ZZ})+D^3(Q_{XX}-Q_{YY})/e_0^2$\\
$4$ & $0$ & $\sum_I S_{IZ}\psi_{I,4}/\nu$\\
$5$ & $P_6+C_5^{(2)}$ & $G_5^{(2)}$\\
$6$ & $0$ & $\sum_I S_{IZ}\psi_{I,6}/\nu+G_6^{(3)}$\\
$7$ & $P_8+C_7^{(2)}+C_7^{(4)}$ & $G_7^{(2)}+G_7^{(4)}$
\end{tabular}
\end{ruledtabular}
\end{table}

The components $S_{IZ}$, $Q_{XX}$, $Q_{YY}$, and $Q_{ZZ}$ in Table~\ref{tab:outgoing-coefficients} are taken in the Cartesian basis
\begin{equation}
\{\mathbf e_X=-(\mathbf N+D\mathbf t)/e_0,\quad \mathbf e_Y=(D\mathbf N-\mathbf t)/e_0,\quad \mathbf e_Z=\mathbf L/L\},
\label{eq:spinning-basis}
\end{equation}
where $S_{IZ}=\mathbf S_I\cdot\mathbf e_Z$ and $Q_{ii}=\mathbf e_i\cdot(\mathbf Q\mathbf e_i)$ for $i\in\{X,Y,Z\}$ (no sum over $i$).

The coefficients $P_2$ and $P_4$ in Table~\ref{tab:outgoing-coefficients} are
\begin{equation}
\begin{aligned}
P_2&=6F+\frac{D[24+(15-\nu)D^2]}{4e_0^2},\\
P_4&=\frac{3F}{2}[35-10\nu+(5-2\nu)D^2]+\frac{D}{64e_0^4}\mathcal P_{D^2}(3360-960\nu,6080-1792\nu,2593-838\nu+\nu^2,35+30\nu+3\nu^2),
\end{aligned}
\label{eq:spinning-P24}
\end{equation}
where $\mathcal P_x(\mathbf a)=\sum_{j=0}^{|\mathbf a|-1}a_j x^j$, with $|\mathbf a|$ the number of entries of $\mathbf a$. The coefficients $P_6$ and $P_8$ are
\begin{equation}
P_6=\frac{F\mathcal P_{D^2}(\mathbf f_6)+e_0^{-6}D\mathcal P_{D^2}(\mathbf d_6)}{1536}+\frac{41\nu\pi^2}{64}\bigl[D(13+2/e_0^2)+3F(e_0^2+4)\bigr],\quad P_8=\frac{F\mathcal P_{D^2}(\mathbf f_8)+e_0^{-8}D\mathcal P_{D^2}(\mathbf d_8)}{2211840}+P_8^{(\pi^2)},
\label{eq:spinning-P68}
\end{equation}
where the vectors of coefficients of $\mathcal P_{D^2}$ for $P_6$ are
\begin{equation*}
\mathbf f_6=\begin{pmatrix}
40320 \nu^{2} - 960000 \nu + 887040 \\
34560 \nu^{2} - 334848 \nu + 241920 \\
2304 \nu^{2} - 2880 \nu + 2880
\end{pmatrix},
\quad
\mathbf d_6=\begin{pmatrix}
(\mathbf f_6)_0 \\
142080 \nu^{2} - 2894848 \nu + 2607360 \\
183168 \nu^{2} - 3007808 \nu + 2599488 \\
-3 \nu^{3} + 100599 \nu^{2} - 1176049 \nu + 945405 \\
- 10 \nu^{3} + 19362 \nu^{2} - 100830 \nu + 72006 \\
- 15 \nu^{3} - 45 \nu^{2} + 315 \nu - 63
\end{pmatrix} .
\end{equation*}
The vectors $\mathbf f_8$ and $\mathbf d_8$ in Eq.~\eqref{eq:spinning-P68} are
\begin{align*}
\mathbf f_8&=\begin{pmatrix}
-87091200\nu^3+6104448000\nu^2-26671088640\nu+15567552000 \\
-145152000\nu^3+4847385600\nu^2-13520471040\nu+6227020800 \\
-49766400\nu^3+559180800\nu^2-936483840\nu+326592000 \\
- 1658880 \nu^{3} + 2073600 \nu^{2}
\end{pmatrix} ,
\\
\mathbf d_8&=\begin{pmatrix}
(\mathbf f_8)_0 \\
-464486400\nu^3+27230361600\nu^2-111314462720\nu+63308044800 \\
-1005834240\nu^3+48041241600\nu^2-180310842368\nu+98921088000 \\
-1121955840\nu^3+41863403520\nu^2-140102292480\nu+72867548160 \\
675\nu^4-669357540\nu^3+18097540050\nu^2-51284840132\nu+24461361315 \\
2835\nu^4-196010820\nu^3+3250012530\nu^2-6943301156\nu+2823079635 \\
4725 \nu^{4} - 20239740 \nu^{3} + 99526590 \nu^{2} - 99640476 \nu + 34512885 \\
4725 \nu^{4} + 8100 \nu^{3} + 28350 \nu^{2} - 56700 \nu + 13365
\end{pmatrix} .
\end{align*}
The term $P_8^{(\pi^2)}$ in Eq.~\eqref{eq:spinning-P68} is
\begin{equation*}
\begin{aligned}
P_8^{(\pi^2)}=\frac{\nu\pi^2}{184320}\Bigl\{&
[2975735-688800\nu+(948023-334560\nu)D^2]\bigl[D(13+2/e_0^2)+3F(e_0^2+4)\bigr]\\
&-24D^4[(51811-23370\nu)(F+D/e_0^4)+(29671-25830\nu)D^3/e_0^4]\Bigr\}.
\end{aligned}
\end{equation*}

For the terms linear in the spins in Table~\ref{tab:outgoing-coefficients}, $\psi_{I,2}=\nu(1+3/X_I)(F+D)$ and
\begin{equation}
\begin{aligned}
\psi_{I,4}=\frac{\nu}{24e_0^2}[6F\mathcal P_{D^2}(\mathbf p_I)+D\mathcal P_{D^2}(\mathbf q_I)], \quad \psi_{I,6}=X_J\left[\frac{F}{8}\mathcal P_{e_0^2}(\boldsymbol\alpha)+\frac{D}{384e_0^4}\mathcal P_{e_0^2}(\boldsymbol\beta)\right],
\end{aligned}
\label{eq:spinning-psi46}
\end{equation}
where the vectors $\mathbf p_I$ and $\mathbf q_I$ in $\psi_{I,4}$ are
\begin{align*}
\mathbf p_I&=(X_J/X_I)(105-18\nu,129-30\nu,24-12\nu)+(168-21\nu,216-37\nu,48-16\nu),\\
\mathbf q_I&=(X_J/X_I)(630-108\nu,564-144\nu,15-27\nu)+(1008-126\nu,960-180\nu,60-42\nu).
\end{align*}
The vectors $\boldsymbol\alpha$ and $\boldsymbol\beta$ that enter $\psi_{I,6}$ in Eq.~\eqref{eq:spinning-psi46} are
\begin{equation*}
\boldsymbol\alpha=
\begin{pmatrix}
2340&-1500&740&-84&-12&1\\
1560&-1782&1356&-360&36&0\\
60&-123&144&-96&36&-6
\end{pmatrix}\mathbf m_6,\qquad
\boldsymbol\beta=
\begin{pmatrix}
-1944&54&516&-54&-36&6\\
19764&-5901&-342&273&90&-33\\
139188&-109341&64490&-9519&-822&175\\
32988&-47847&41950&-15549&3054&-259\\
84&-405&906&-1071&594&-129
\end{pmatrix}\mathbf m_6 ,
\end{equation*}
where $\mathbf m_6=(1,X_J,X_J^2,X_J^3,X_J^4,X_J^5)^{\mathsf T}$.

The coefficients $\psi_{I,2}$, $\psi_{I,4}$, and $\psi_{I,6}$ give the terms in Table~\ref{tab:outgoing-coefficients} that are linear in the spins. For the remaining terms of degree $d$ in the spins, with $(p,d)=(5,2),(6,3),(7,2),(7,4)$, we compute
\begin{align*}
a_p^{(d)}=[\lambda^{p+1}]\bigl\{\arg[\mathbf e_r(f_{\rm c})\cdot(\mathbf n_0+i\mathbf t_0)]-\arg[\mathbf N_{<p}\cdot(\mathbf n_0+i\mathbf t_0)]\bigr\}_{(d)},\quad \mathcal R=\nu^{-1}[\lambda^p]\Bigl\{\sum_I\mathbf R_I\cdot[\mathbf S_I(f_{\rm c})-\mathbf S_{I,<p}]\Bigr\}_{(d)} ,
\end{align*}
where $\lambda=L^{-1}$ at fixed $e_0$, $\mathbf t_0=\mathbf e_z\times\mathbf n_0$, and $\mathbf R_I=\mathbf S_I\times\partial_{\mathbf S_I}$. The longitude $f_{\rm c}$ and the spins $\mathbf S_I(f_{\rm c})$ are obtained from Eqs.~\eqref{eq:gauss-recursion} and \eqref{eq:gauss-endpoint} without radiation reaction or the tail, with $r$, $t$, and $\mathbf h$ scaled by $L^2$, $L^3$, and $L$, respectively. The quantities $\mathbf N_{<p}$ and $\mathbf S_{I,<p}$ are obtained from Eq.~\eqref{eq:spinning-conservative-outgoing} by retaining only indices below $p$ in Eq.~\eqref{eq:spinning-operator}, and $\{\,\}_{(d)}$ selects terms of degree $d$ in the spins. From $\mathcal R$ and $a_p^{(d)}$, we obtain
\begin{equation}
G_p^{(d)}=\sum_{a+b=d}\mathcal I_{\Lambda_{ab}}(\mathcal L)\mathcal R_{ab},\qquad C_p^{(d)}=a_p^{(d)}-(D\partial_D-p)G_p^{(d)},\qquad \mathcal I_{\Lambda}(x)=\frac{1-\prod_{\sigma\in\Lambda}(1-x/\sigma)}{x},
\label{Gpd}
\end{equation}
where $\mathcal R_{ab}$ is the part of $\mathcal R$ of degree $a$ in $\mathbf S_1$ and $b$ in $\mathbf S_2$, and $\Lambda_{ab}$ contains the positive values of $\ell_1(\ell_1+1)+\ell_2(\ell_2+1)$ with nonnegative $\ell_1\in\{a,a-2,\ldots\}$ and $\ell_2\in\{b,b-2,\ldots\}$. The operator $\mathcal L$ is $-\sum_I\mathbf R_I\cdot\mathbf R_I$, where $\mathbf R_I=\mathbf S_I\times\partial_{\mathbf S_I}$. The coefficients $G_p^{(d)}$ and $C_p^{(d)}$ are given in Appendix~\ref{app:nonlinear}.

For the terms $\mathbf a_{\rm 2.5PN}$ and $\mathbf a_{\rm 4PN}^{\rm spin,RR}$ in Eq.~\eqref{eq:spinning-pn-input}, Eqs.~\eqref{eq:gauss-recursion} and \eqref{eq:gauss-endpoint} give
\begin{equation}
\begin{aligned}
\delta\mathbf Y=\mathcal J[\mathbf F_{\rm r}(\mathbf Y^-)]+\mathcal J\bigl\{(\partial_{\mathbf Y}\mathbf F_{\rm c})^-\mathcal J[\mathbf F_{\rm r}(\mathbf Y^-)]+(\partial_{\mathbf Y}\mathbf F_{\rm r})^-\mathcal J[\mathbf F_{\rm c}(\mathbf Y^-)]\bigr\},\quad \delta X^+=\left.\left[\left(\partial_{\mathbf Y}X-\frac{X'_{\rm c}}{u'_{\rm c}}\partial_{\mathbf Y}u\right)\delta\mathbf Y\right]_{\rm c}\right|_{f_{\rm c}} ,
\end{aligned}
\end{equation}
where $\delta\mathbf Y$ is the change in $\mathbf Y(f)$ due to $\mathbf a_{\rm 2.5PN}$ and $\mathbf a_{\rm 4PN}^{\rm spin,RR}$ in Eq.~\eqref{eq:spinning-pn-input} relative to the conservative solution at the same longitude $f$, retained through $\lambda^8$, and $\delta X^+$ is the change in $X$ including the shift of the outgoing root of $u=0$. The operator $\mathcal J$ is defined by $\mathcal J[X](f)=\int_{-F}^{f}X(s)\,\mathrm ds$. In $\delta X^+$, $X=\mathbf e_r$ or $\mathbf S_I$, and a prime denotes a derivative with respect to $f$. The superscript $-$ and the subscript $\mathrm c$ denote evaluation at $\mathbf Y^-=\mathbf Y(-F)$ and on the solution with radiation reaction and the tail omitted, respectively. The function $\mathbf F_{\rm c}$ gives $d\mathbf Y/df$ with radiation reaction and the tail omitted, and $\mathbf F_{\rm r}$ is the contribution to $d\mathbf Y/df$ from $\mathbf a_{\rm 2.5PN}+\mathbf a_{\rm 4PN}^{\rm spin,RR}$ with $\mathbf T_I=0$. In the NW convention, the direct torque $\mathbf T_I^{\mathrm{3.5PN,RR}}$ is a total time derivative whose primitive vanishes at both asymptotes, so it does not change the outgoing spins. The full result for the direction of the outgoing momentum and the outgoing spins is
\begin{equation}
\begin{aligned}
\mathbf n^+=\mathbf N_{\rm c}+\lambda^5P_5\mathbf t_0+\lambda^7(P_7\mathbf t_0-P_2P_5\mathbf n_0)+\lambda^8\bigl([\lambda^8]\delta\mathbf e_r^++T_8\mathbf t_0\bigr),\quad \mathbf S_I^+=\mathbf S_{I,\rm c}+\lambda^7[\lambda^7]\delta\mathbf S_I^+,
\end{aligned}
\label{eq:spinning-outgoing-assembly}
\end{equation}
where $\mathbf N_{\rm c}$ and $\mathbf S_{I,\rm c}$ are given in Eq.~\eqref{eq:spinning-conservative-outgoing} and $P_2$ is given in Eq.~\eqref{eq:spinning-P24}. The coefficient $P_5$ is the correction to the angle from $\mathbf a_{\rm 2.5PN}$ without spin, and $P_7$ includes $\mathbf a_{\rm 3.5PN}$ and the iteration of $\mathbf a_{\rm 2.5PN}$ with the 1PN dynamics without spin. The term $T_8/L^8$ is due to $\mathbf a_{\rm 4PN}^{\rm tail}$.
The coefficients $P_5$ and $P_7$ in Eq.~\eqref{eq:spinning-outgoing-assembly} are
{
\footnotesize
\begin{equation}
\begin{aligned}
P_5&=\nu\left[\frac{2(121e_0^2+304)F}{15D}+\frac{2(72e_0^4+1069e_0^2+134)}{45e_0^2}\right],\\
P_7&=\nu\left[\frac{48(7e_0^2+8)F^2}{5}+\frac{F}{420D}\mathcal P_{e_0^2}(146262-47474\nu,112167-98917\nu,23958-11389\nu)\right]+\frac{\nu}{6300e_0^4}\mathcal P_{e_0^2}\begin{pmatrix}
-84420-9380\nu\\
763776+7560\nu\\
2956443-1332275\nu\\
522966-1017485\nu\\
77040-15120\nu
\end{pmatrix} .
\end{aligned}
\end{equation}
}

The spin-dependent contributions from radiation reaction in Eq.~\eqref{eq:spinning-outgoing-assembly} are
\begin{align}
[\lambda^8]\delta\mathbf e_r^+&=-P_5(\mathbf n_3^+\cdot\mathbf t_0)\mathbf n_0+\nu\sum_{W=S,\xi}\left[A_W W_z^-\mathbf t_0+(B_{xW}W_x^-+B_{yW}W_y^-)\mathbf e_z\right],\label{eq:rr-orbit-spin}\\
[\lambda^7]\delta\mathbf S_I^+&=\frac{\nu}{2}\left(1+\frac{3}{X_I}\right)\left\{\frac{16\nu}{5}(F+D)\left[(7e_0^2+8)F+(2e_0^2+13)D\right]-D^2P_5\right\}\mathbf e_z\times\mathbf S_I^-,\label{eq:rr-outgoing-spins}
\end{align}
where $\mathbf n_3^+$ is the coefficient of $L^{-3}$ in Eq.~\eqref{eq:spinning-outgoing-series}, $\mathbf S^-=\mathbf S_1^-+\mathbf S_2^-$, $\boldsymbol\xi^-=(X_2/X_1)\mathbf S_1^-+(X_1/X_2)\mathbf S_2^-$, and $W_i^-=\mathbf W^-\cdot\mathbf e_i$. The coefficients in Eq.~\eqref{eq:rr-orbit-spin} are
\begin{equation}
A_W=-\frac{P/e_0^4+FQ/D+F^2U}{225},\qquad B_{xW}=\frac{P+DFQ+F^2U}{225De_0^3},\qquad B_{yW}=\frac{DP+FQ+DF^2U}{225De_0^3},
\label{eq:rr-orbit-polynomials}
\end{equation}
where $P$, $Q$, and $U$ are obtained by applying $\mathcal P_{e_0^2}$ to the respective vectors in Table~\ref{tab:rr-orbit}.

\begin{table}[htbp]
\caption{The coefficients of $P$, $Q$, and $U$ in Eq.~\eqref{eq:rr-orbit-polynomials}.}
\label{tab:rr-orbit}
\begin{ruledtabular}
\footnotesize
\begin{tabular}{clll}
 & $P$ & $Q$ & $U$\\
\hline
$A_S$ & $(-5360,62376,403518,101201,4320)$ & $(282720,255000,28335)$ & $(34560,30240)$\\
$A_\xi$ & $(-4020,45922,281596,63547,3240)$ & $(199050,171630,19605)$ & $(25920,22680)$\\
$B_{xS}$ & $(2728,64866,-45261,-23773,1440)$ & $(-5360,-113680,-28740,5565)$ & $(0,-53760,-12360,15120)$\\
$B_{x\xi}$ & $(2036,49292,-33757,-18651,1080)$ & $(-4020,-85530,-22590,4035)$ & $(0,-40320,-9270,11340)$\\
$B_{yS}$ & $(-2632,-61754,45169,19217)$ & $(-5360,-108320,65020,46725,1935)$ & $(0,53760,29640)$\\
$B_{y\xi}$ & $(-1984,-46808,33898,14894)$ & $(-4020,-81510,48390,35610,1530)$ & $(0,40320,22230)$
\end{tabular}
\end{ruledtabular}
\end{table}

The correction $T_8/L^8$ in Eq.~\eqref{eq:spinning-outgoing-assembly} is given by
\begin{equation}
T_8=2\nu(7B-D\partial_D B+2A_E)+\nu\int_0^\infty\left[2\left(\ln\frac{2x}{L}+\gamma_{\rm E}\right)(D\partial_D-7)W+\frac{2\pi xW/D+DJ}{e_0^2}\right]dy ,
\label{eq:scattering-single-tail-integral}
\end{equation}
where $x=\omega L^3$ and $y=x/D^3$, $\omega$ is the angular frequency of the radiation, $\partial_D$ is taken at fixed $y$, $\gamma_{\rm E}$ is the Euler--Mascheroni constant, $W$ is the spectrum of the energy radiated at leading quadrupole order with $\int_0^\infty W\,\mathrm dy=A_E$, $J$ is the spectrum from the tail for the component of angular momentum along $\mathbf e_z$, and $B$ is given in Eq.~\eqref{eq:scattering-tail-spectra}. The conservative part of $T_8$ is obtained from the time integral of the tail Hamiltonian~\cite{Bini_2017}.
The leading energy loss per unit $\mu$ is $\nu A_E/L^7$, with
\begin{equation}
A_E=\frac{2}{15}\left[(37e_0^4+292e_0^2+96)F+\frac{D}{3}(673e_0^2+602)\right].
\end{equation}
The energy and the component of angular momentum along $\mathbf e_z$ lost through the tail, each per unit $\mu$, are $\nu L^{-10}\int_0^\infty 2\pi xW\,\mathrm dy$ and $\nu L^{-7}\int_0^\infty J\,\mathrm dy$, respectively~\cite{PhysRevD.104.104020}. The linear response relation gives the dissipative part of $T_8$ from the energy and angular momentum lost through the tail~\cite{Bini_2021}. The expressions for $W$, $J$, and $B$ in Eq.~\eqref{eq:scattering-single-tail-integral} are
\begin{equation}
\begin{split}
W={}&\frac{16D^3x^2}{5\pi e_0^4}\left[\frac23(u_1^2+u_2^2-u_1u_2)+2u_3^2\right],\qquad J=\frac{128D^3x^2}{5e_0^4}u_3(u_1-u_2),\\
270B={}&(1332e_0^4+10512e_0^2+3456)[F\ln(e_0/2)-\operatorname{Im}\operatorname{Li}_2(e^{2iF})]\\
&+(765e_0^4+11376e_0^2+7224)F-(6301e_0^2+4934)D+(8076e_0^2+7224)D\ln(2D^2/e_0),
\end{split}
\label{eq:scattering-tail-spectra}
\end{equation}
where $\operatorname{Li}_2(e^{2iF})=\sum_{n=1}^{\infty}e^{2inF}/n^2$. We use $(u_1,u_2,u_3)=(-\mathcal K_0-x\mathcal K_1,-D^2\mathcal K_0+x\mathcal K_1,-D^2\mathcal K_1+x\mathcal K_0)$, with $\mathcal K_0=e^{\pi y/2}K_{iy}(e_0y)/D$ and $\mathcal K_1=e_0e^{\pi y/2}K'_{iy}(e_0y)/D^2$, where $K_{iy}(z)$ is the modified Bessel function of the second kind and the prime denotes a derivative with respect to its argument.

In summary, Eq.~\eqref{eq:spinning-outgoing-assembly} gives the direction of the outgoing momentum through 4PN and the outgoing spins through 3.5PN for arbitrary incoming spin orientations. Several contributions can be checked against previous results. For $\mathbf S_2^-=0$, we recover the corrections to $\mathbf n^+$ obtained from the changes in the osculating orbit of Ref.~\cite{cheng2025effectsblackholeenvironments} due to the 1PN acceleration, SO coupling at 1.5PN, the spin-induced mass quadrupole at 2PN, and radiation reaction at 2.5PN. For aligned spins, the spin-dependent part of the conservative scattering angle agrees exactly with Ref.~\cite{trestini2026constantsmotionfundamentalfrequencies} through 4PN at fixed incoming energy and canonical orbital angular momentum, including the terms quadratic and quartic in the spins at 4PN. For two Kerr black holes with aligned spins, we also recover the SO terms through 3.5PN and the terms quadratic in the spins through 3PN in the 3PM expansion of Ref.~\cite{Vines_2019}. The spin-independent correction due to radiation reaction agrees with Ref.~\cite{bini2025radiationreactioncorrectionscatteringbinary} through 3.5PN.

After converting to the covariant convention for the impact parameter, we find agreement with Ref.~\cite{clark2026binaryblackholescattering} through 3PM for the conservative contributions to both the azimuthal scattering angle $f^++F-\pi$ and the polar scattering angle $-\arcsin(\mathbf n^+\cdot\mathbf e_z)$. For two Kerr black holes, this comparison covers all terms quadratic in the spins through 4PN and the cubic and quartic terms involving only one spin. The agreement extends through 4PM for the spin-independent part of the angle and for the terms linear in the spins in both the azimuthal and polar scattering angles~\cite{clark2026binaryblackholescattering,jakobsen2023conservativescatteringspinningblack}. At linear order in the spins, all three components of $\mathbf S_{I,\rm c}$ agree with Ref.~\cite{jakobsen2023conservativescatteringspinningblack} through 4PM and 3PN for both bodies. The contributions from radiation reaction to both the azimuthal and polar scattering angles agree with Ref.~\cite{jakobsen2023dissipativescatteringspinningblack} at 3PM and 4PM. For $\mathbf S_I^-\parallel\mathbf n^-$, the leading contribution of radiation reaction to the change in $\mathbf S_I\cdot(\mathbf e_z\times\mathbf n^-)$ agrees with the leading PN terms at 3PM and 4PM~\cite{jakobsen2023dissipativescatteringspinningblack}. 

Independently, a conservative hyperbolic quasi-Keplerian (QK) solution for aligned spins through 3.5PN is derived in Appendix~\ref{app:qk}. Evaluating Eq.~\eqref{eq:qk-angle} at the two asymptotes gives the same conservative scattering angle after the conserved quantities are expressed in terms of the same incoming state. Finally, our analytic results agree with the direct numerical integration of the equations of motion, including radiation reaction and the 4PN retarded tail.

\section{Displacement memory of spinning compact binary scattering at 4PN}
\label{sec:memory}

Using the 4PN result for the direction of the outgoing momentum derived above, we can now compute the displacement memory in the gravitational waveform generated by the scattering of a spinning compact binary through the 4PN order. The waveform is defined on the celestial sphere centered on the source at future null infinity, for which we use the angular coordinates $x^A=(\Theta,\Phi)$, the metric $q_{AB}=\operatorname{diag}(1,\sin^2\Theta)$ and the complex dyad $m^A=(1,-i\csc\Theta)/\sqrt{2}$. The waveform is
\begin{equation*}
H(u,\Theta,\Phi)=C_{AB}m^Am^B=\lim_{R\to\infty}Rh,
\end{equation*}
where $h=h_+-ih_\times$ is the complex strain, $u$ is retarded time and $C_{AB}$ is the Bondi shear defined by the asymptotic angular metric $g_{AB}=R^2q_{AB}+RC_{AB}+\mathcal{O}(1)$ in the Bondi coordinates. The displacement memory is $\Delta H=H^+-H^-$, where $H^\pm=\lim_{u\to\pm\infty}H(u)$ at fixed direction $(\Theta,\Phi)$. We write its multipolar decomposition as
\begin{equation}
	\Delta H =\sum_{l,m}\Delta H_{l,m}{}_{-2}Y_{lm}(\Theta,\Phi),
\end{equation}
with $\Delta H_{l,m}=\Delta H_{l,m}^\text{(o)}+\Delta H_{l,m}^\text{(n)}$, where $\Delta H_{l,m}^\text{(o)}$ and $\Delta H_{l,m}^\text{(n)}$ are the ordinary and null contributions, respectively. Defining the frequency-domain waveform to be $\tilde H(\omega)=\int_{-\infty}^\infty du\,e^{i\omega u}H(u)$, we have
\begin{equation}
\tilde H(\omega\to 0)\sim \frac{i\Delta H}{\omega}.
\end{equation}

At fixed $e_0=\sqrt{1+2E_nL^2}>1$, the ordinary and null contributions to the displacement memory scale as $L^{-2}$ and $L^{-7}$, respectively~\cite{Favata_2011} (see also Ref.~\cite{Dutta:2025swu} for Keplerian parabolic orbits). However, it should be noted that the ordinary contribution does not always dominate over the null contribution for a gravitational two-body scattering. Along the radiation-capture boundary,\footnote{The radiation-capture boundary is defined by the vanishing of the outgoing relative velocity at future timelike infinity ($\mathbf v^+=\mathbf 0$) and is distinct from the threshold for direct plunge.} the square of the incoming relative speed scales as $L^{-7}$, so ordinary and null memory enter at the same order. The fixed-speed PM expansion is nonuniform along the radiation-capture boundary. The fixed-$e_0$ PN expansion is also nonuniform in this limit and requires special care, which will be considered elsewhere. In the following, we simply assume that the effect of gravitational radiation reaction is sufficiently weak such that the usual PN power counting works.

\begin{figure}[htbp]
	\centering
	\includegraphics[width=0.8\columnwidth]{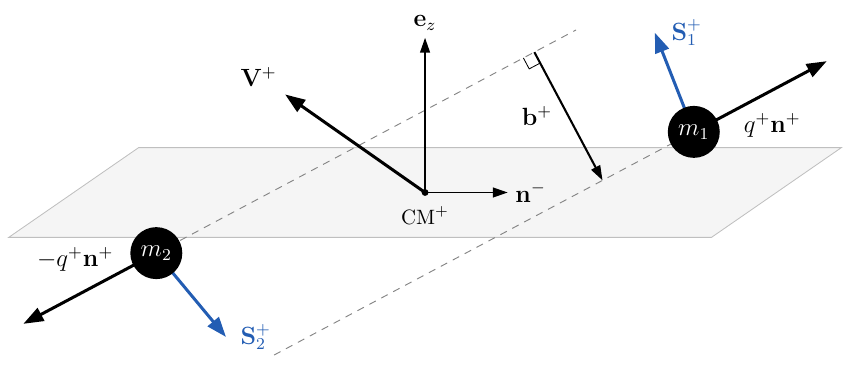}
	\caption{Schematic of the two bodies in $\mathrm{CM}^+$. The vector $\mathbf b^+$ separates the outgoing asymptotes (dashed lines). The shaded plane is the incoming orbital plane, and $\mathbf V^+$ is the recoil velocity of $\mathrm{CM}^+$ relative to $\mathrm{CM}^-$.}
	\label{fig:outgoing}
\end{figure}

\subsection{Ordinary displacement memory}
In $\mathrm{CM}^-$, the total energy and momentum carried away by gravitational radiation are
\begin{equation}
(E_{\rm gw},\mathbf P_{\rm gw})=\int d\Omega_2\,(1,\mathbf n)\frac{dE_{\rm gw}}{d\Omega_2},\qquad \frac{dE_{\rm gw}}{d\Omega_2}=\int_{-\infty}^{\infty}du\,\frac{|\dot H(u,\Omega_2)|^2}{16\pi},
\label{eq:memory-radiation}
\end{equation}
where $\mathbf n$ is the unit vector in the direction $\Omega_2$ of the gravitational radiation. The total energy $\mathcal E^+$ of the two bodies in $\mathrm{CM}^+$ and the velocity $\mathbf V^+$ of $\mathrm{CM}^+$ relative to $\mathrm{CM}^-$ are
\begin{equation}
\mathcal E^+=\sqrt{(\mathcal E^--E_{\rm gw})^2-|\mathbf P_{\rm gw}|^2},\qquad \mathbf V^+=-\frac{\mathbf P_{\rm gw}}{\mathcal E^--E_{\rm gw}}.
\end{equation}
The initial and final four-momenta of the two bodies in $\mathrm{CM}^-$ are then given by
\begin{equation}
(E_I^\pm,\mathbf p_I^\pm)=\mathcal B(\mathbf V^\pm)\left(\sqrt{m_I^2+(q^\pm)^2},(-1)^{I+1}q^\pm\mathbf n^\pm\right),\qquad \mathbf v_I^\pm=\frac{\mathbf p_I^\pm}{E_I^\pm},
\label{eq:memory-momenta}
\end{equation}
where $\mathbf V^-=\mathbf 0$, $\mathcal B(\mathbf V^+)$ is the boost from $\mathrm{CM}^+$ to $\mathrm{CM}^-$, $q^\pm=q(\mathcal E^\pm)$, and $\mathbf n^+$ is given in Eq.~\eqref{eq:spinning-outgoing-series}. Writing $\Delta X\equiv X^+-X^-$, we have~\cite{Cao_2026}
\begin{equation}\label{scattering_memory_spherical}
	\Delta H_{l,m}^\text{(o)}=\sum_{I} \Delta\left[\frac{4m_I|\mathbf{v}_I|^2F_l(|\mathbf{v}_I|)}{\sqrt{1-|\mathbf{v}_I|^2}}\,Y_{lm}^*(\theta_I,\phi_I)\right],
\end{equation}
where $(\theta_I,\phi_I)$ is the direction of $\mathbf v_I$, and
\begin{equation}
	F_l(v)=4\pi\sqrt{\frac{(l-2)!}{(l+2)!}}\frac{(1-v^2)^2}{2v^2}\int_{-1}^1dz\,\frac{P_l(z)}{(1-vz)^3},
\end{equation}
where $P_l(z)$ denotes the Legendre polynomial of degree $l$. For the PN expansion we can use the relation
\begin{equation}
v^2 F_l(v)=F_l(1)\frac{2^{l-1}(l+1)(l+2)(l!)^2}{(2l+1)!}\,v^l\,{}_2F_1\left(\frac{l-1}{2},\frac l2;l+\frac32;v^2\right),
\label{eq:memory-kernel}
\end{equation}
where $F_l(1)=4\pi\sqrt{\frac{(l-2)!}{(l+2)!}}$ and ${}_2F_1$ is the Gauss hypergeometric function.

\subsection{Null displacement memory}
Projecting $dE_{\rm gw}/d\Omega_2$ in Eq.~\eqref{eq:memory-radiation} onto $Y_{lm}$ for $l\geq2$ gives~\cite{Favata_2011}
\begin{equation}
	\Delta H_{l,m}^\text{(n)}
	=16\pi\sqrt{\frac{(l-2)!}{(l+2)!}}\,\int_{-\infty}^{\infty}dt'\int d\Omega_2 \,\frac{|\dot H(t')|^2}{16\pi}\,Y_{lm}^*.
	\label{null_memory_formula}
\end{equation}
Perturbatively, $H(u)$ can be approximated by the waveform at lower order. Through 4PN we need $\dot H$ only through relative 1.5PN order. At fixed $e_0$, we can expand $\dot H$ in powers of $1/L$. Substituting this expansion into Eq.~\eqref{eq:memory-radiation} gives
\begin{equation}
	\dot H=\frac{1}{L^5}\sum_{a=0}^{3}\frac{N_a(\tau,\Omega_2)}{L^a},\qquad \frac{dE_{\rm gw}}{d\Omega_2}=\frac{1}{16\pi L^7}\sum_{k=0}^{3}\frac{1}{L^k}\int_{-\infty}^{\infty}d\tau\sum_{a=0}^{k}N_a N_{k-a}^*,
	\label{eq:memory-flux}
\end{equation}
where $\tau\equiv u/L^3$. We obtain the instantaneous part of $\dot H$ from the waveform of Ref.~\cite{Will_1996}, with the spin contributions expressed in the NW convention~\cite{Maia_2017}. We integrate over $f$ using $d\tau=L^{-3}(dt/df)\,df$, with the orbit and $dt/df$ obtained through 1.5PN from Eqs.~\eqref{eq:gauss-reconstruction} and \eqref{eq:gauss-recursion}. The first spin contribution enters $N_2$ through the current quadrupole. The spin contributions to $N_3$ arise from the mass quadrupole, the current octupole and the SO correction to the orbit. The contribution of the tail in $N_3$ to $dE_{\rm gw}/d\Omega_2$ can be evaluated in the frequency domain as
\begin{equation}
\left(\frac{dE_{\rm gw}}{d\Omega_2}\right)_{\rm tail}=\frac{1}{16\pi L^{10}}\int_{-\infty}^{\infty}dx\,|x|\left|\int_{-\infty}^{\infty}d\tau\,e^{ix\tau}N_0(\tau,\Omega_2)\right|^2.
\label{eq:memory-flux-tail}
\end{equation}

\subsection{Result}
Combining the ordinary and null contributions, we obtain the complete displacement memory. At 4PN, only modes with $2\leq l\leq10$ contribute, and the result can be expanded as
\begin{equation}
\Delta H_{l,m}=\sum_{k=l}^{10}\frac{H_{l,m,k}^{\rm(o)}}{L^k}+\sum_{k=\max(7,l+3)}^{10}\frac{H_{l,m,k}^{\rm(n)}}{L^k},
\label{eq:memory-result}
\end{equation}
where the coefficients of $L^{-k}$ follow from Eqs.~\eqref{eq:memory-momenta}, \eqref{eq:memory-kernel} and \eqref{eq:memory-flux}, retaining the $\ln L$ dependence of the 4PN tail. The null contribution has $l\leq7$ and first depends on the spins at 3.5PN. $H_{l,m,k}^{\rm(o)}$ and $H_{l,m,k}^{\rm(n)}$ can be evaluated using numerical integration in Eqs.~\eqref{eq:memory-flux} and \eqref{eq:memory-flux-tail}.

In the test-mass limit, our result for the ordinary contribution agrees through 4PN with the result for equatorial scattering in Kerr spacetime (see Ref.~\cite{Cao_2026} for explicit expressions in terms of the scattering angle $\chi$). For vanishing spins, we recover the null contribution of Ref.~\cite{Favata_2011} at leading 2.5PN order and that of Ref.~\cite{bini2026radiatedenergyspectrumradiated} at orders $G^4$ and $G^5$ through 4PN. We also find that the NW and covariant spin supplementary conditions~\cite{Will_1996,Maia_2017} give the same spin-dependent terms in the null contribution through 4PN.

\section{Conclusion}
\label{sec:conclusion}

In this paper, we have applied the Gauss equations to the scattering of two spinning compact objects. This approach relies only on the integrability of the unperturbed Kepler problem and does not require the perturbed system to be integrable. Although the recursive solution of the Gauss equations allows us to reconstruct the entire orbit, if we are interested only in the asymptotic states before and after scattering, there is no need to solve explicitly for the trajectory as a function of time.

The iteration of lower-order perturbations can give rise to interesting physical effects. For instance, under the NW spin supplementary condition, the 3.5PN dissipative torque integrates to zero over the entire scattering process. Nevertheless, radiation reaction at 2.5PN perturbs the orbit and thereby alters the spin precession, leading to a nonzero correction to the outgoing spins at 3.5PN.

The calculation can in principle be pushed to higher PN orders, and we note that radiation reaction can significantly affect the scattering as the incoming speed decreases. Near the threshold for radiation capture, neither the PN expansion at fixed $e_0$ nor the PM expansion at fixed incoming speed is uniformly valid. How to construct a uniformly valid perturbative expansion in this regime remains an interesting question for future study.

\clearpage
\appendix
\section{Nonlinear-in-spin contributions to conservative scattering}
\label{app:nonlinear}
For the coefficients $G_p^{(d)}$ and $C_p^{(d)}$ in Table~\ref{tab:outgoing-coefficients}, we use $x=e_0^2$ and $\boldsymbol\sigma_I=\mathbf S_I/X_I$ in the basis of Eq.~\eqref{eq:spinning-basis}. For $p\in\{5,7\}$,
\begin{align*}
G_p^{(2)}&=\sum_I\left[(A_{pI}+\kappa_I\bar A_{pI})\frac{3\sigma_{IZ}^2-|\boldsymbol\sigma_I|^2}{2}+(B_{pI}+\kappa_I\bar B_{pI})(\sigma_{IX}^2-\sigma_{IY}^2)\right]+\sum_{i=X,Y,Z}V_{pi}\sigma_{1i}\sigma_{2i},
\quad C_p^{(2)}=\sum_I R_{pI}|\boldsymbol\sigma_I|^2 .
\end{align*}
For each coefficient in the second column, we sum over $j$ at fixed $p$. The contribution of row $j$ is
\begin{equation}
\frac{w_j}{h}\left(\frac{bD^3F^2}{x}+F\sum_{k=-2}^{2}f_k x^k+D\sum_{k=-3}^{2}d_k x^k\right),\qquad
(w_0,w_1,\ldots)=\begin{cases}(1,X_I,\nu,X_I\nu,\nu^2)&\text{for } (A,\bar A,B,\bar B,R),\\ (1,\nu,\nu^2)&\text{for } (V_X,V_Y,V_Z).\end{cases}
\end{equation}
\par\begingroup
\setlength{\jot}{0pt}
\footnotesize
\renewcommand{\arraystretch}{0.875}
\setlength{\arraycolsep}{3.7pt}
\noindent\makebox[\linewidth]{$\begin{array}{@{}cccrr|rrrrr|rrrrrr@{}}
\hline\hline
p & \text{term} & j & h & b & f_{-2} & f_{-1} & f_0 & f_1 & f_2 & d_{-3} & d_{-2} & d_{-1} & d_0 & d_1 & d_2\\
\hline
\noalign{\vskip2pt}
5 & A & 0 & 4 & 0 & 0 & 0 & -23 & 8 & 0 & 0 & 0 & -6 & -16 & 7 & 0 \\
5 & A & 1 & 12 & 0 & 0 & 0 & -99 & -60 & 0 & 0 & 0 & -14 & -124 & -21 & 0 \\
5 & A & 2 & 12 & 0 & 0 & 0 & 17 & 10 & 0 & 0 & 0 & 2 & 22 & 3 & 0 \\
\noalign{\vskip1.5pt}
5 & \bar A & 0 & 8 & 0 & 0 & 0 & -72 & -48 & 0 & 0 & 0 & -9 & -94 & -17 & 0 \\
5 & \bar A & 1 & 1 & 0 & 0 & 0 & -2 & -1 & 0 & 0 & 0 & 0 & -3 & 0 & 0 \\
5 & \bar A & 2 & 8 & 0 & 0 & 0 & 0 & 12 & 0 & 0 & 0 & -1 & 6 & 7 & 0 \\
\noalign{\vskip1.5pt}
5 & B & 0 & 8 & 0 & 0 & 0 & 0 & -15 & 0 & 0 & 0 & 3 & -11 & -7 & 0 \\
5 & B & 1 & 8 & 0 & 0 & 0 & 0 & 9 & 0 & 0 & 0 & 1 & 1 & 7 & 0 \\
5 & B & 2 & 24 & 0 & 0 & 0 & 0 & -6 & 0 & 0 & 0 & 1 & -4 & -3 & 0 \\
\noalign{\vskip1.5pt}
5 & \bar B & 0 & 16 & 0 & 0 & 24 & -36 & 42 & 0 & 0 & 18 & -27 & 22 & 17 & 0 \\
5 & \bar B & 1 & 8 & 0 & 0 & 12 & -18 & -3 & 0 & 0 & 0 & 12 & -21 & 0 & 0 \\
5 & \bar B & 2 & 48 & 0 & 0 & -24 & 36 & 0 & 0 & 0 & 6 & -53 & 80 & -21 & 0 \\
\noalign{\vskip1.5pt}
5 & R & 0 & 4 & 0 & 0 & 0 & 69 & 6 & 0 & 0 & -6 & 31 & 50 & 0 & 0 \\
5 & R & 1 & 12 & 0 & 0 & 0 & 177 & 18 & 0 & 0 & -14 & 75 & 134 & 0 & 0 \\
5 & R & 2 & 12 & 0 & 0 & 0 & -39 & -6 & 0 & 0 & 2 & -13 & -34 & 0 & 0 \\
\noalign{\vskip1.5pt}
5 & V_X & 0 & 4 & 0 & 0 & 18 & 15 & 30 & 0 & 0 & 9 & 0 & 45 & 9 & 0 \\
5 & V_X & 1 & 12 & 0 & 0 & -12 & 21 & -6 & 0 & 0 & 3 & -26 & 41 & -15 & 0 \\
\noalign{\vskip1.5pt}
5 & V_Y & 0 & 4 & 0 & 0 & -18 & 69 & 12 & 0 & 0 & -9 & 9 & 63 & 0 & 0 \\
5 & V_Y & 1 & 12 & 0 & 0 & 12 & -15 & -18 & 0 & 0 & -3 & 29 & -47 & 0 & 0 \\
\noalign{\vskip1.5pt}
5 & V_Z & 0 & 4 & 0 & 0 & 0 & -192 & -60 & 0 & 0 & 0 & -33 & -210 & -9 & 0 \\
5 & V_Z & 1 & 4 & 0 & 0 & 0 & -16 & 4 & 0 & 0 & 0 & -3 & -14 & 5 & 0 \\
\noalign{\vskip1.5pt}
\hline
\noalign{\vskip2pt}
7 & A & 0 & 96 & 0 & 0 & 0 & -9972 & -1056 & 528 & 0 & 324 & -2619 & -9659 & 1379 & 75 \\
7 & A & 1 & 672 & 0 & 0 & 0 & -125820 & -100320 & -6090 & 0 & 1764 & -19803 & -163351 & -50315 & -525 \\
7 & A & 2 & 168 & 0 & 0 & 0 & 9468 & 9372 & 210 & 0 & 0 & 861 & 13781 & 4513 & -105 \\
7 & A & 3 & 288 & 0 & 0 & 0 & 2448 & 9312 & 2040 & 0 & 84 & -375 & 5965 & 7667 & 459 \\
7 & A & 4 & 288 & 0 & 0 & 0 & 24 & -1224 & -360 & 0 & -12 & 93 & -367 & -1193 & -81 \\
\noalign{\vskip1.5pt}
7 & \bar A & 0 & 128 & 0 & 0 & 0 & -12672 & -11616 & -912 & 0 & 162 & -1863 & -17015 & -6389 & -95 \\
7 & \bar A & 1 & 112 & 0 & 0 & 0 & -3348 & -4224 & -273 & 0 & 0 & -252 & -5186 & -2407 & 0 \\
7 & \bar A & 2 & 448 & 0 & 0 & 0 & 8184 & 20256 & 3360 & 0 & 126 & -245 & 16131 & 15193 & 595 \\
7 & \bar A & 3 & 4 & 0 & 0 & 0 & -1 & 26 & 5 & 0 & 0 & -1 & 6 & 25 & 0 \\
7 & \bar A & 4 & 128 & 0 & 0 & 0 & 48 & -96 & -192 & 0 & 2 & -7 & 89 & -245 & -79 \\
\noalign{\vskip1.5pt}
7 & B & 0 & 320 & 0 & 0 & -360 & 150 & -6990 & -990 & 0 & -270 & 817 & -3259 & -5353 & -125 \\
7 & B & 1 & 2240 & 0 & 0 & -4200 & 15330 & 23370 & 4410 & 0 & -630 & -3123 & 24501 & 17287 & 875 \\
7 & B & 2 & 672 & 0 & 0 & 420 & -1239 & 990 & 819 & 0 & -126 & 869 & -2038 & 2075 & 210 \\
7 & B & 3 & 192 & 0 & 0 & 0 & 174 & -6 & -318 & 0 & -6 & 37 & 233 & -261 & -153 \\
7 & B & 4 & 576 & 0 & 0 & 24 & -144 & -36 & 216 & 0 & -6 & 65 & -323 & 243 & 81 \\
\noalign{\vskip1.5pt}
7 & \bar B & 0 & 1280 & -1920 & -2880 & 22080 & -24360 & 33480 & 4440 & -2700 & 12780 & -4943 & 461 & 26687 & 475 \\
7 & \bar B & 1 & 1120 & -5040 & -2520 & 10080 & -6615 & -20295 & -105 & 0 & -630 & 13969 & -26443 & -6351 & 0 \\
7 & \bar B & 2 & 13440 & 33600 & 6720 & -82320 & 36540 & 103680 & -44100 & -6300 & 19740 & -176371 & 252797 & -60421 & -8925 \\
7 & \bar B & 3 & 96 & 96 & -24 & 276 & -789 & 567 & 45 & 0 & -6 & 43 & -397 & 435 & 0 \\
7 & \bar B & 4 & 2304 & -384 & 192 & -2304 & 5712 & -3840 & 0 & -60 & 492 & -2579 & 6233 & -5037 & 711 \\
\noalign{\vskip1.5pt}
7 & R & 0 & 12 & 0 & 0 & 0 & 5784 & 1557 & 9 & 81 & -540 & 2088 & 5345 & 376 & 0 \\
7 & R & 1 & 12 & 0 & 0 & 0 & 7185 & 2745 & 45 & 63 & -474 & 2139 & 7357 & 890 & 0 \\
7 & R & 2 & 24 & 0 & 0 & 0 & -6339 & -3852 & -99 & 0 & 114 & -1149 & -7714 & -1541 & 0 \\
7 & R & 3 & 72 & 0 & 0 & 0 & -3831 & -3978 & -171 & 42 & -174 & -57 & -5852 & -1939 & 0 \\
7 & R & 4 & 36 & 0 & 0 & 0 & 147 & 351 & 27 & -3 & 18 & -39 & 331 & 218 & 0 \\
\noalign{\vskip1.5pt}
7 & V_X & 0 & 64 & -432 & -432 & 2664 & 4536 & 6024 & 408 & -270 & 1053 & 1614 & 7268 & 3520 & 15 \\
7 & V_X & 1 & 480 & 1440 & 360 & -6840 & 2400 & 7920 & -2520 & -450 & 1245 & -13086 & 16592 & -2576 & -405 \\
7 & V_X & 2 & 576 & -192 & 96 & -1200 & 3072 & -1848 & 0 & -30 & 249 & -1370 & 3500 & -2616 & 387 \\
\noalign{\vskip1.5pt}
7 & V_Y & 0 & 64 & 432 & 432 & -2664 & 9792 & 5520 & 120 & 270 & -1215 & 465 & 11675 & 2005 & 0 \\
7 & V_Y & 1 & 480 & -1440 & -360 & 6840 & -4800 & -27000 & -1800 & 450 & -1515 & 14061 & -24817 & -15299 & 0 \\
7 & V_Y & 2 & 576 & 192 & -96 & 1200 & -3216 & 1848 & 864 & 30 & -267 & 1469 & -4025 & 3393 & 0 \\
\noalign{\vskip1.5pt}
7 & V_Z & 0 & 64 & 0 & 0 & 0 & -49776 & -28608 & -816 & 0 & 1026 & -9639 & -59175 & -11397 & -15 \\
7 & V_Z & 1 & 32 & 0 & 0 & 0 & 312 & 3312 & 336 & 0 & 102 & -533 & 2083 & 2281 & 27 \\
7 & V_Z & 2 & 64 & 0 & 0 & 0 & 48 & 672 & 0 & 0 & 10 & -67 & 349 & 471 & -43 \\
\hline\hline
\end{array}$}\par
\endgroup
\newpage

For the terms cubic and quartic in the spins, we use the moments of $(1+e_0\cos f)^3$ with respect to $1$, $\cos(2f)$ and $\cos(4f)$ over $f\in[-F,F]$,
\begin{equation}
M_0=(2+3x)F+\frac{D}{3}(11+4x),\qquad M_2=\frac{3xF}{2}+\frac{D}{10}(8x+9-2/x),\qquad M_4=\frac{4D^7}{35x^2}.
\end{equation}
For a vector $\mathbf a$, the corresponding integrals of $(a_X\cos f+a_Y\sin f)^2$ and $(a_X\cos f+a_Y\sin f)^4$ are
\begin{equation}
N_2=\frac{M_0 b+M_2 v}{2},\qquad N_4=\frac{3M_0 b^2+4M_2 bv+M_4(2v^2-b^2)}{8},
\end{equation}
where $b=a_X^2+a_Y^2$ and $v=a_X^2-a_Y^2$. We define
\begin{equation}
H_3(\mathbf a)=a_Z(M_0|\mathbf a|^2-5N_2),\qquad H_4(\mathbf a)=3M_0|\mathbf a|^4-30|\mathbf a|^2N_2+35N_4.
\end{equation}
With $H_{dj}=[t^j]H_d(\boldsymbol\sigma_1+t\boldsymbol\sigma_2)$, the direct contributions to $G_6^{(3)}$ and $G_7^{(4)}$ are
\begin{equation}
\begin{aligned}
G_{\rm dir}^{(3)}&=u_1 H_{30}+v_1 H_{31}+v_2 H_{32}+u_2 H_{33},\\
G_{\rm dir}^{(4)}&=-\frac18(C_{\mathrm{ES}^4,1}H_{40}+C_{\mathrm{BS}^3,1}H_{41}+\kappa_1\kappa_2 H_{42}+C_{\mathrm{BS}^3,2}H_{43}+C_{\mathrm{ES}^4,2}H_{44}),
\end{aligned}
\label{eq:nonlinear-direct}
\end{equation}
where $u_I=C_{\mathrm{BS}^3,I}-3X_J\kappa_I/4$, $v_I=[(3+X_J)\kappa_I-2X_J]/4$ and $J\ne I$. The coefficients $C_{\mathrm{BS}^3,I}$ and $C_{\mathrm{ES}^4,I}$ describe the spin-induced octupole and hexadecapole of body $I$, respectively, and both are unity for a Kerr black hole.

For the iteration of the lower-order perturbations, we use $\mathbf Q$ in Eq.~\eqref{eq:spinning-quadrupole} and define
\begin{equation}
c_Q=Q_{ZZ}-\frac{\operatorname{tr}\mathbf Q}{3},\qquad v_Q=\frac{Q_{XX}-Q_{YY}}2,\qquad \mathbf W=\frac12\sum_I(3+X_I)\boldsymbol\sigma_I,\qquad \mathbf k_I=\kappa_I\boldsymbol\sigma_I+\boldsymbol\sigma_J .
\end{equation}
With $V(\mathbf a,\mathbf b)=a_X b_X-a_Y b_Y$ and $b_I=k_{IX}^2+k_{IY}^2$, we obtain $C_6^{(3)}=0$, and
\begin{equation}
\small
\begin{aligned}
G_6^{(3)}&=G_{\rm dir}^{(3)}+\alpha(W_X Q_{XZ}-W_Y Q_{YZ})+W_Z(3c_Q T_1/2+\gamma v_Q)-\frac14\sum_I X_J\Bigl\{\alpha\bigl[2k_{IZ}V(\boldsymbol\sigma_I,\mathbf k_I)+\sigma_{IZ} V(\mathbf k_I,\mathbf k_I)\bigr]+\frac{T_5}{2}\sigma_{IZ} b_I\Bigr\},\\
G_7^{(4)}&=G_{\rm dir}^{(4)}+\frac{T_1}{8}\left(\frac{4D^2}{x}Q_{YZ}^2-9c_Q^2\right)-\frac{3T_2}{4}c_Q v_Q+\frac{T_3}{4}(v_Q^2+Q_{XY}^2)-\frac{T_4}{2}Q_{XZ}^2+\mathcal W\left[15F+D\left(\frac{33}{x}-\frac{26}{x^2}+\frac8{x^3}\right)\right],\\
C_7^{(4)}&=\mathcal W\left[105F+\frac{D}{x^4}(279D^6+511D^4+385D^2+105)\right],
\\
\mathcal W &=\sum_I\frac{\kappa_I^2|\boldsymbol\sigma_I|^4}{60}+\frac{|\boldsymbol\sigma_1|^2|\boldsymbol\sigma_2|^2}{18},
\end{aligned}
\label{eq:nonlinear-cubic-quartic}
\end{equation}
where $G_{\rm dir}^{(3)}$ and $G_{\rm dir}^{(4)}$ are given in Eq.~\eqref{eq:nonlinear-direct} and
\begin{equation}
\begin{aligned}
\alpha&=D(31-16/x)/6+F(3x/2+3-2/x),
\\
\gamma&=D(25+14/x-24/x^2)/6+F(12-3x/2-8/x),\\
T_1&=D(13+2/x)+3F(x+4),
\\
T_2&=D(29-6/x-8/x^2)+3F(x+12-8/x),\\
T_3&=D(75-70/x+56/x^2-16/x^3)+F(21x+24),\\
T_4&=D(49-21/x+2/x^2)+3F(5x+9-4/x),
\\
T_5&=D(18-5/x+2/x^2)+F(6x+9).
\end{aligned}
\end{equation}
The last term in $G_7^{(4)}$ ensures that $\langle G_7^{(4)}\rangle=0$, where the average is taken independently over the directions of both spins at fixed magnitudes. It follows from Eq.~\eqref{Gpd} that $C_7^{(4)}=\langle a_7^{(4)}\rangle$.

\newpage
\section{Conservative quasi-Keplerian orbit for nonprecessing spins at 3.5PN}
\label{app:qk}
In this appendix, we derive the conservative quasi-Keplerian (QK) parametrization of elliptic, hyperbolic and parabolic orbits through 3.5PN for nonprecessing spins. We then show how to obtain the hyperbolic solution from the elliptic solution by an analytic continuation.

\subsection{Algorithm}

We choose $\mathbf{e}_z$ along the orbital angular momentum, and write $\mathbf{r}=r(\cos\phi\,\mathbf{e}_x+\sin\phi\,\mathbf{e}_y)$. For spins parallel or antiparallel to the orbital angular momentum, the motion is planar and the spins remain constant through 3.5PN. We use the spin-independent part of the acceleration in modified harmonic coordinates through 3PN~\cite{blanchet2024postnewtoniantheorygravitationalwaves} and the spin-dependent part in harmonic coordinates with the covariant spin supplementary condition through 3.5PN~\cite{Marsat_2013,Boh__2013,Boh__2015,Marsat_2015}.

With $s=1/r$ and $h=r^2\dot\phi$, we solve $\dot E_n=\dot L=0$ order by order for $E_n(s,\dot r,h)$ and $L(s,\dot r,h)$. We fix the terms in $L$ independent of $s$ by matching the total angular momentum $J_z=\nu L+S_{1z}+S_{2z}$ to that of two free particles~\cite{Boh__2013}, where $S_{Iz}=\mathbf S_I\cdot\mathbf e_z$. For given incoming spins in the respective rest frames, $\mathcal E^-$ and $J_z$ thus fix the same $E_n$ and $L$ as in the NW convention, although the impact parameter depends on the choice of worldlines.

Inverting the relations for $E_n$ and $L$ order by order gives
\begin{equation}
\dot r^2=R(s)=(s_+-s)(s-s_-)T(s),\qquad \dot\phi=P(s),
\label{eq:qk-integrals}
\end{equation}
where $s_\pm$ are the two roots of $R(s)$ that reduce to $(1\pm e_0)/L^2$ at Newtonian order, with $e_0=\sqrt{1+2E_nL^2}>0$. Both $R(s)$ and $P(s)$ are polynomials of degree seven. We define the radial anomaly $v_r$ and the radial eccentricity $e_r$ by
\begin{equation}
s=\frac{s_++s_-}{2}(1+e_r\cos v_r),\qquad e_r=\frac{s_+-s_-}{s_++s_-}.
\label{eq:qk-radial}
\end{equation}
Changing variables from $s$ to $v_r$ in Eq.~\eqref{eq:qk-integrals} and expanding through 3.5PN gives
\begin{equation}
s^2\frac{dt}{dv_r}=\frac{1}{\sqrt{T(s)}}=\sum_{j=0}^{5}A_j s^j,\qquad \frac{d\phi}{dv_r}=\frac{P(s)}{s^2\sqrt{T(s)}}=\sum_{j=0}^{5}B_j s^j.
\label{eq:qk-quadratures}
\end{equation}
For elliptic and hyperbolic QK orbits, we introduce the true anomaly $v$ and choose the angular eccentricity $e_\phi$ such that $d\phi/dv$ contains no term proportional to $\cos v$~\cite{Memmesheimer_2004,Henry_2023,Cho_2018,Usseglio_2025}. We relate $v_r$ to $v$ by
\begin{equation}
\cos v_r=\frac{\cos v+\beta}{1+\beta\cos v},\qquad \frac{dv_r}{dv}=\frac{\sqrt{1-\beta^2}}{1+\beta\cos v},\qquad e_\phi=\frac{e_r+\beta}{1+\beta e_r}.
\label{eq:qk-anomaly}
\end{equation}
Since $d\phi/dv_r=1$ at Newtonian order, a correction $\delta\beta$ at any PN order changes $d\phi/dv$ by $-\delta\beta\cos v$ at that order, which fixes $\beta$ recursively.

\subsection{Result}

 For elliptic ($E_n<0$) and hyperbolic ($E_n>0$) QK orbits, we define the eccentric anomalies $u_{e}$ and $u_h$, respectively, by~\cite{AIHPA_1985__43_1_107_0,Tessmer_2012,De_Vittori_2014}
\begin{equation}
r_{e}=a_{e}(1-e_r\cos u_{e}),\qquad r_h=a_h(e_r\cosh u_h-1),\qquad a_{e}=\frac{s_++s_-}{2s_+s_-},\qquad a_h=-\frac{s_++s_-}{2s_+s_-},
\label{eq:qk-radii}
\end{equation}
where $u_{e}$ and $u_h$ vanish at periastron. The corresponding true anomalies satisfy 
\begin{equation}
\tan\frac{v_{e}}{2}=\sqrt{\frac{1+e_\phi}{1-e_\phi}}\tan\frac{u_{e}}{2},\qquad \tan\frac{v_h}{2}=\sqrt{\frac{e_\phi+1}{e_\phi-1}}\tanh\frac{u_h}{2}.
\label{eq:qk-half-angles}
\end{equation}
For both elliptic and hyperbolic QK orbits, Eqs.~\eqref{eq:qk-quadratures} and \eqref{eq:qk-anomaly} give the finite expansions
\begin{equation}
\frac{d\phi}{dv}=\sum_{j=0}^{5}b_j\cos(jv),\qquad \frac{dt}{dv}=\left(\alpha+\eta\frac{e_\phi+\cos v}{1+e_\phi\cos v}\right)\frac{du}{dv}+\sum_{j=0}^{3}c_j\cos(jv),
\label{eq:qk-expansions}
\end{equation}
where $b_1=0$ and $du/dv=\sqrt{|1-e_\phi^2|}/(1+e_\phi\cos v)$. We multiply the second relation in Eq.~\eqref{eq:qk-expansions} by $(1+e_\phi\cos v)^2$ and determine $\alpha,\eta$ and $c_j$ by matching powers of $\cos v$. Integrating the angular equation from periastron gives
\begin{equation}
\phi-\phi_p=K\left[v+\sum_{j=2}^{5}f_{\phi j}\sin(jv)\right],\qquad K=b_0,\qquad f_{\phi j}=\frac{b_j}{jK}.
\label{eq:qk-angle}
\end{equation}
The spin-induced octupoles contribute to $K$ at 3.5PN through the term
\begin{equation}
K\big|_{\rm oct}=-\frac{3(3+2e_0^2)}{L^7}\sum_I C_{\mathrm{BS}^3,I}\frac{S_{Iz}^3}{X_I^3}.
\label{eq:qk-octupole}
\end{equation}
Integrating $dt/dv$ in Eq.~\eqref{eq:qk-expansions} from periastron gives the two time equations
\begin{align}
n_{e}(t-t_p)&=u_{e}-e_{te}\sin u_{e}+g_{e}(v_{e}-u_{e})+\sum_{j=1}^{3}f_{ej}\sin(jv_{e}),\label{eq:qk-bound-time}\\
n_h(t-t_p)&=e_{th}\sinh u_h-u_h+g_hv_h+\sum_{j=1}^{3}f_{hj}\sin(jv_h),\label{eq:qk-hyperbolic-time}
\end{align}
where $n_{e}=2\pi/T_r$ and $T_r$ is the radial period. For $\sigma=e,h$ the coefficients in Eq.~\eqref{eq:qk-expansions} give
\begin{equation}
n_{e}^{-1}=\alpha_{e}+c_{e0},\quad n_h^{-1}=-\alpha_h,\quad e_{te}=-n_{e}\eta_{e},\quad e_{th}=n_h\eta_h,\quad g_\sigma=n_\sigma c_{\sigma0},\quad f_{\sigma j}=\frac{n_\sigma c_{\sigma j}}{j}.
\label{eq:qk-time-elements}
\end{equation}
For a hyperbolic QK orbit, evaluating Eq.~\eqref{eq:qk-angle} at the two asymptotes gives the scattering angle
\begin{equation}
\chi=2K\left[v_h^++\sum_{j=2}^{5}f_{\phi j}\sin(jv_h^+)\right]-\pi,\qquad v_h^+=\arccos(-1/e_\phi).
\label{eq:qk-scattering}
\end{equation}
\par
\begin{figure}[htbp]
\centering
\includegraphics[width=0.7\columnwidth]{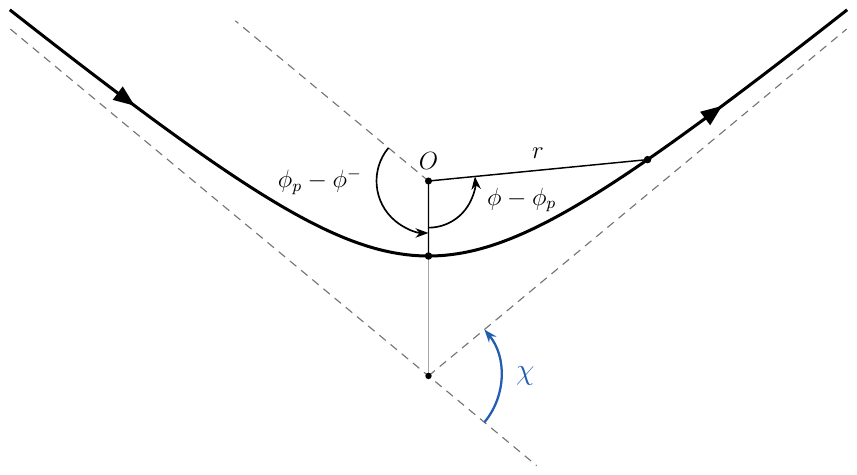}
\caption{Schematic of a hyperbolic QK orbit in relative polar coordinates $(r,\phi)$ in the CM frame. The separation $r$ is measured from the origin $O$ and the angle $\phi-\phi_p$ from the direction of periastron. The scattering angle $\chi$ satisfies $\phi_p-\phi^-=\phi^+-\phi_p=(\pi+\chi)/2$, where $\phi^\pm=\lim_{t\to\pm\infty}\phi(t)$.}
\label{fig:qk-hyperbolic}
\end{figure}
\noindent
For a parabolic QK orbit, $E_n=s_-=0$. We integrate Eq.~\eqref{eq:qk-quadratures} directly in terms of $w=\tan(v_r/2)$ to obtain
\begin{equation}
r=\frac{1+w^2}{s_+},\qquad t-t_p=2\sum_{j=0}^{5}A_j s_+^{j-2}I_{j-1}(w),\qquad \phi-\phi_p=2\sum_{j=0}^{5}B_j s_+^j I_{j+1}(w),
\label{eq:qk-parabola}
\end{equation}
where $I_m(w)=\int_0^w(1+x^2)^{-m}dx$. Starting with $I_{-1}=w+w^3/3$, $I_0=w$ and $I_1=\arctan w$, we obtain for $2\leq m\leq6$,
\begin{equation}
I_m=\frac{w}{2(m-1)(1+w^2)^{m-1}}+\frac{2m-3}{2(m-1)}I_{m-1}.
\end{equation}
The full PN expansions of the QK coefficients in terms of $E_n$, $L$, and $S_{Iz}$ are not displayed here owing to their length.

We retain arbitrary values of the spin-induced quadrupole and octupole coefficients $\kappa_I$ and $C_{\mathrm{BS}^3,I}$. For vanishing spins, our results agree with the elliptic~\cite{Memmesheimer_2004,bini2026nexttonexttoleadinggravitationalradiationreactioncorrections} and hyperbolic~\cite{bini2026nexttonexttoleadinggravitationalradiationreactioncorrections} QK solutions through 3PN. At fixed $L$, we also recover Eq.~\eqref{eq:qk-parabola} through 3PN from the nonspinning hyperbolic solution as $E_n\to0^+$. For nonprecessing spins, our elliptic solution reproduces the SO terms of Ref.~\cite{Henry_2023} through 2.5PN and the $S^2$ terms through 3PN. Through 3.5PN, we find agreement with Ref.~\cite{trestini2026constantsmotionfundamentalfrequencies} for $n_e$, $K$ and $\chi$, including the parabolic limit of $\chi$. In the test-mass limit with $\kappa_1=C_{\mathrm{BS}^3,1}=1$, our elliptic solution agrees through 3.5PN with the parametrization of equatorial geodesics in Kerr spacetime given in Ref.~\cite{laxman2026quasikeplerianparametrizationeccentricequatorial}; taking $E_n\to0^-$ at fixed $L$, we recover Eq.~\eqref{eq:qk-parabola} through 3.5PN. Finally, we have tested our QK solutions against direct numerical integration of the conservative equations of motion.

\subsection{Elliptic-to-hyperbolic mapping}

We can now extend the 3PN elliptic-to-hyperbolic mapping for nonspinning binaries~\cite{bini2026nexttonexttoleadinggravitationalradiationreactioncorrections} to nonprecessing spins through 3.5PN. We denote by a superscript ``c'' the analytic continuation from $E_n<0$ (elliptic QK orbit, denoted by the subscript ``$e$'') to $E_n>0$ (hyperbolic QK orbit, denoted by the subscript ``$h$'') at fixed $L$ and spins, with
\begin{equation}
u_{e}\mapsto i u_h,\qquad v_{e}\mapsto v_h,\qquad \sqrt{1-e_0^2}\mapsto i\sqrt{e_0^2-1}.
\end{equation}
Eqs.~\eqref{eq:qk-radii} and \eqref{eq:qk-angle} give $a_h=-a_{e}^{\mathrm c}$, while $e_r,e_\phi,K$ and $f_{\phi j}$ continue directly. In the time equation, the term $g_{e}(v_{e}-u_{e})$ also contributes to the coefficient of $u_h$. After analytic continuation and multiplication by $i$, this coefficient in Eq.~\eqref{eq:qk-bound-time} is $-(1-g_{e}^{\mathrm c})$. Restoring the coefficient $-1$ of Eq.~\eqref{eq:qk-hyperbolic-time} gives
\begin{equation}
n_h={i n_{e}^{\mathrm c}}/{\mathcal D},\qquad e_{th}={e_{te}^{\mathrm c}}/{\mathcal D},\qquad g_h={i g_{e}^{\mathrm c}}/{\mathcal D},\qquad f_{hj}={i f_{ej}^{\mathrm c}}/{\mathcal D},\qquad \mathcal D=1-g_{e}^{\mathrm c}.
\label{eq:qk-map}
\end{equation}
Dividing both sides of the time equation by $\mathcal D$, which depends on the spins through $g_{e}^{\mathrm c}$, leaves the coordinate time $t$ unchanged. The time equations obtained independently for the two orbits satisfy Eq.~\eqref{eq:qk-map} through 3.5PN.

\section{Scattering example}
\begin{figure}[htbp]
	\centering
	\includegraphics[width=0.53\columnwidth]{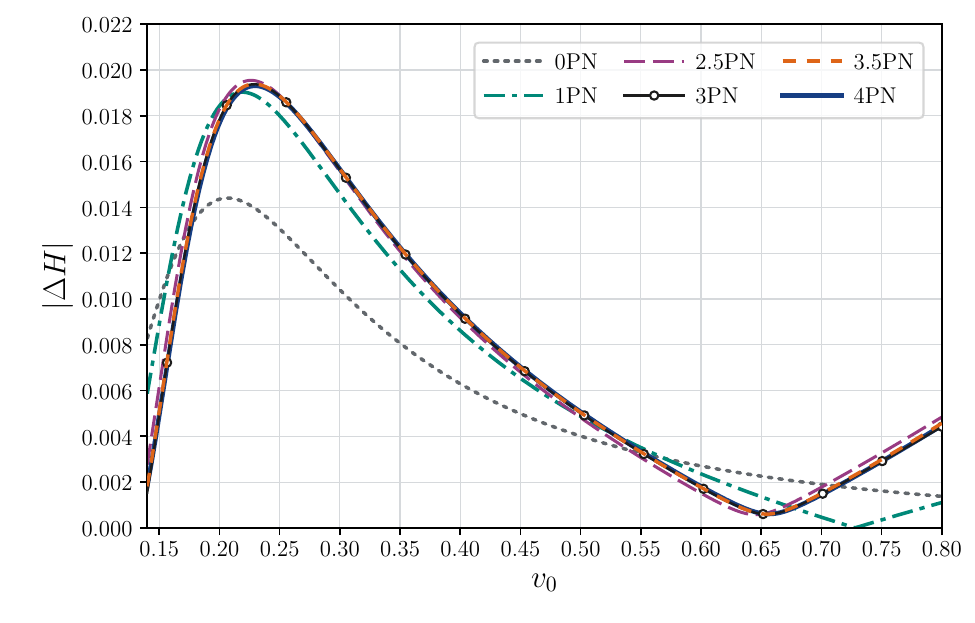}
	\caption{Magnitude of the displacement memory in the direction of $\mathbf b$ as a function of $v_0$.}
	\label{fig:plot_memory_example}
\end{figure}

In this appendix, we show the result of a concrete scattering example, with $m_1/m_2=2$, $|\mathbf b|=40$, ${\mathbf S_1^-}/{m_1^2}=(0.6,-0.2,0.6)$, and ${\mathbf S_2^-}/{m_2^2}=(-0.3,0.7,-0.4)$, where both bodies are Kerr black holes and the spin components are given in the basis $\{\mathbf b/|\mathbf b|,\mathbf n^-,\mathbf e_z\}$. Figure~\ref{fig:plot_memory_example} shows $|\Delta H|$ as a function of the incoming relative speed $v_0=|\mathbf v^-|$, computed at various PN orders according to Eq.~\eqref{eq:memory-result}. Note that $v_0\in (0,2)$, and $\Delta H^{\rm(n)}$ is quite small in this example.

\newpage
\bibliographystyle{apsrev4-2}
\bibliography{paper}
\end{document}